# Monolithic graphene-silicon photonics for optical neural networks

Ting Wang[1†], Zhengyi Cao[2†], Zhenyu Zhao[3,4†], Haiqi Guan[1],
Wei Cheng[5], Jiagui Wu[6], Yun Wu[2*], Zengguang Cheng[3,4] and Junjia Wang[1,7*]

[1] *School of Integrated Circuits, Southeast University, Nanjing 210096, China*

[2] *CETC Key Laboratory of Carbon-based Electronics, Nanjing Electronic Devices Institute, Nanjing 210016, China*

[3] *College of Integrated Circuits & Micro-Nano Electronics, Fudan University, Shanghai 200433, China*

[4] *Shaoxin Laboratory, Shaoxing 312000, China*

[5] *College of Computer Science and Technology, National University of Defense Technology, Changsha 410073, China*

[6] *School of Physical Science and Technology, Southwest University, Chongqing 400715, China*

[7] *Luniere, Jiangsu, China*

[†] These authors contributed equally to this work.

[*]Email: wuyun012@126.com; junjia_wang@seu.edu.cn

## Abstract

Monolithic integration remains challenging for optical neural networks, as input encoding, programmable phase control, and nonlinear activation typically rely on distinct device technologies. Here we demonstrate monolithic graphene-silicon photonics integrating electro-absorption modulators, Mach-Zehnder phase shifters, and nonlinear microrings. The modulator exhibits a modulation depth of 8 dB, an electro-optic bandwidth of 33 GHz, and an open eye diagram at 50 Gbit/s, with a capacitive switching energy of 86 fJ/bit. The 50 μm phase shifter achieves an extrapolated half-wave voltage-length product of 0.352 V·cm. The microring enables reconfigurable nonlinear activation, prov iding at least nine reconstructed activation responses through gate-voltage and wavelength tuning. Neural-network experiments achieve 84.16% peak CIFAR-10 test accuracy and a mean average precision of 0.552 on the Common Objects in Context val2017 subset. We further project a throughput of 409.6 TOPS for a $64 \times 64$ implementation of the architecture. These results establish a foundation for scalable, energy-efficient optical neural networks through monolithic graphene–silicon photonics.

# Introduction

Neural networks for image recognition and language processing rely on large numbers of matrix operations, placing increasing demands on throughput and energy efficiency as workloads grow. Optical neural networks (ONNs) exploit optical parallelism to accelerate these operations with low propagation latency[1]. Programmable interferometer meshes provide reconfigurable linear transformations[2,3], enabling coherent neural-network inference[4] and complex-valued operations[5,6], with advances in calibration and noise-resilient training[7,8]. Wavelength-multiplexed weight banks, photonic tensor cores, microcomb processors, and diffractive optics offer complementary routes to optical parallelism[9-15]. In situ and forward-only training extend learning to photonic hardware[16-18], while multilayer photonic chips combine linear and nonlinear operations for end-to-end inference[19,20]. Recent advances in chiplet architectures and photonic accelerators further extend optical computation to larger networks and more complex workloads[21-23]. These developments illustrate the evolution of photonic computing from individual computational operations toward integrated neural-network architectures.

Input encoding, programmable linear transformation, and nonlinear activation impose distinct physical requirements on integrated photonic devices. Input encoding requires fast and efficient control of optical amplitude; silicon plasma-dispersion modulators involve trade-offs among efficiency, loss, and bandwidth[24], while lithium niobate and barium titanate offer alternative electro-optic mechanisms and integration strategies[25-29]. Programmable linear transformation requires phase settings that can be maintained with low static power. Thermo-optic phase shifters may introduce thermal crosstalk and require continuous power to maintain programmed phase settings, with a representative silicon device consuming approximately 25 mW to sustain a $\pi$ phase shift[28,30,31]. Electrostatic microelectromechanical devices and nonvolatile phase-change materials provide alternative routes to reducing static weight-holding power[30,32-34]. Nonlinear activation, in turn, requires an intensity-dependent optical response or a photodetection-modulation stage[17,20,35-41]. Although these approaches provide effective solutions for individual functions, implementing them together often requires different active materials and dedicated fabrication steps. These considerations motivate an ONN architecture that combines high-speed input encoding, low-power programmable weight control, and reconfigurable nonlinear activation through monolithic graphene-silicon integration.

Graphene is particularly well suited to such an architecture because electrostatic gating tunes both its optical absorption and dispersion through the Fermi level[42-45]. In a straight waveguide, the resulting change in absorption enables electro-absorption modulation[46-49]. In an interferometer, gate-dependent dispersion produces a controllable phase shift[50-52], with reduced interband absorption in the Pauli-blocked regime[53]. In a microring, resonantly enhanced absorption[54] can induce photothermal detuning, converting input-power variations into a nonlinear transmission response[55,56]. This mechanism complements saturable absorption and gate-tunable third-order optical responses in graphene[57-59]. Graphene-based activation has been investigated in heterojunction microrings, graphene-silicon microring modulators, hybrid slot waveguides, and photonic-crystal cavities, alongside proposals for graphene-on-silicon spiking neurons[60-64]. Advances in graphene transfer and wafer-scale processing[65-67] enable these optical responses to be exploited across different silicon photonic geometries. Together, these capabilities highlight the potential of monolithic graphene-silicon photonics to realize all three computational functions within a unified ONN architecture.

Here we demonstrate a monolithic graphene-silicon optical neural network (GSONN) integrating high-speed input encoding, programmable linear transformation, and reconfigurable nonlinear activation. A four-channel circuit comprising straight-waveguide electro-absorption modulators (EAMs), Mach-Zehnder interferometer (MZI) phase shifters, and nonlinear microring resonators was fabricated using a unified process based on double-layer graphene capacitors (DLGCs). The straight-waveguide EAM combines 8 dB modulation depth and 33 GHz electro-optic bandwidth with open-eye operation at 50 Gbit/s and capacitive switching energy of 86 fJ/bit. The 50 μm MZI phase shifter achieves a phase shift of 0.31 rad at 7 V, corresponding to an extrapolated half-wave voltage-length product ($V_{\pi}L$) of 0.352 V·cm. Gate voltage and operating wavelength offer two degrees of freedom for tuning, yielding at least nine reconstructed activation responses from one microring. Neural network evaluations demonstrate a peak test accuracy of 84.16% on CIFAR-10[68] and a mean average precision (mAP@0.5) of 0.552 for YOLOv5m[69] on a Common Objects in Context (COCO) val2017 subset[70]. The four-channel linear core delivers 1.6 tera-operations per second (TOPS), with a projected throughput reaching 409.6 TOPS at 64 channels. The monolithic integration of all three core computational functions simplifies the hardware architecture of programmable photonic processors and facilitates the development of large-scale ONNs on silicon.

# Results

## Monolithic graphene-silicon ONN architecture

An ONN couples input encoding, linear transformation, and nonlinear activation as successive computational stages (Fig. 1a). Figure 1b illustrates the proposed GSONN architecture. A $1 \times N$ splitter distributes the optical carrier across N channels, where EAMs encode input signals in the optical amplitudes. The Reck MZI mesh is designed to perform a programmable linear transformation through its internal and external phase settings[2]. Microring resonators at the mesh outputs provide power-dependent nonlinear transmission, followed by photodetection for electrical readout. A four-channel silicon chip incorporating all three device types was fabricated (Supplementary Fig. 1), with the graphene integration process and related material and structural characterization described in Supplementary Note 1 and Supplementary Figs. 2-4.

The DLGC stack consists of two monolayer graphene sheets separated by a 30-nm-thick $HfO_2$ dielectric. Applying a gate voltage across the dielectric modulates the carrier density and Fermi level of graphene, thereby tuning its absorptive and dispersive responses[43-45]. The evanescent field of the guided mode overlaps both sheets, so changes in graphene conductivity alter the modal propagation loss and effective refractive index. As illustrated in Fig. 1c, interband absorption is suppressed by Pauli blocking once the Fermi-level magnitude, $|E_f|$, exceeds half the photon energy. At 1550 nm, the photon energy is 0.80 eV, placing the threshold near $|E_f|$ = 0.40 eV. Finite temperature and spectral broadening soften the drop in absorption near this threshold.

The architecture exploits the complementary optical responses of graphene in three distinct silicon photonic geometries. In the straight waveguide, gate-controlled graphene absorption modulates transmitted intensity (Fig. 1d)[46,48,49]. In the MZI, gate-dependent changes in the effective index of the DLGC-loaded arm produce a differential phase shift, extracted from the interference spectrum (Fig. 1e)[50-53]. In the microring, absorption-induced photothermal detuning shifts the resonance with increasing input power[55,56]. At a fixed operating wavelength, the resulting power-dependent transmission defines a nonlinear transfer function, which can be reshaped electrically by changing the cavity loss and initial detuning (Fig. 1f). Gate voltage and operating wavelength thus provide two degrees of freedom for tuning the nonlinear response. These geometries assign the required computational functions to the three stages of the GSONN architecture.

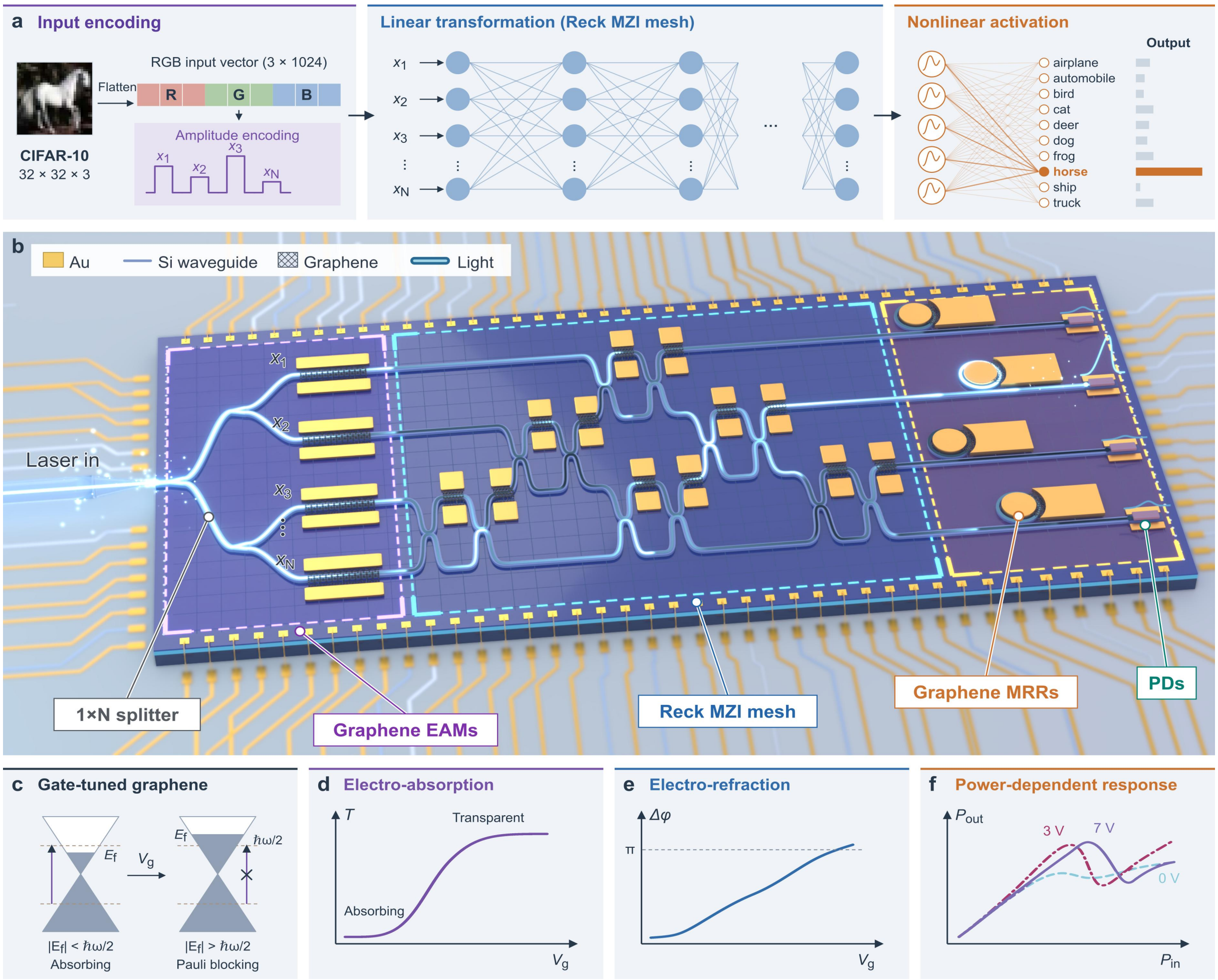

**Fig. 1. Monolithic graphene-silicon photonics for optical neural networks. a.** Schematic of an ONN for image classification, illustrated using an example image from the CIFAR-10 dataset. **b.** GSONN architecture comprising N input channels, an N × N Reck MZI mesh, and N nonlinear activation units. Input encoding, programmable linear transformation, and reconfigurable nonlinear activation are implemented using distinct silicon photonic geometries employing a common DLGC design. **c.** Fermi-level tuning and Pauli blocking in graphene. **d.** Gate-controlled electro-absorption in a straight-waveguide intensity modulator for input encoding. **e.** Gate-controlled phase modulation in a Mach-Zehnder interferometer for programmable linear transformation. **f.** Electrically tunable nonlinear transmission in a microring resonator for nonlinear activation. Panels c-f are schematic. MRR, microring resonator; PD, photodetector.

## High-speed input encoding and programmable phase control

The straight-waveguide EAM and asymmetric MZI (Fig. 2a,b) share a nominal silicon waveguide width of 500 nm and height of 220 nm, with DLGC interaction lengths of 110 μm and 50 μm, respectively. In both devices, the overlapping graphene sheets define the active region, and a gate voltage applied across the $HfO_2$ dielectric through separate contacts tunes the graphene optical response. Figure 2c illustrates the Fermi-level dependence of the complex optical conductivity of graphene. The real component, Re $\sigma$, governs optical absorption, whereas the imaginary component, plotted as $-$Im $\sigma$, contributes to the dispersive response[43-45]. When $|E_f|$ exceeds half the photon energy ($\hbar\omega/2$), Pauli blocking suppresses interband absorption, producing a pronounced change in Re $\sigma$ near this threshold. Within the Pauli-blocked regime, electrical gating tunes the modal effective index through graphene’s dispersive response while interband absorption remains suppressed[50-53].

In the EAM, electrical gating modulates the transmitted intensity by tuning graphene absorption. At 1550 nm, transmission varied little between 0 and 2 V, rose most steeply around 4-5 V, and approached saturation at higher biases (Fig. 2d), consistent with Pauli blocking of interband absorption. The EAM achieved a static modulation depth of 8 dB over 0-10 V, with a local modulation efficiency of 1.6 dB/V at 5 V. At 1550 nm and 0 V, the active graphene-silicon section introduced an excess optical loss of 0.12 dB/μm relative to a bare silicon waveguide of the same length and geometry. Small-signal measurements yielded a 3-dB electro-optic bandwidth of approximately 33 GHz, and the modulator showed an open eye diagram at 50 Gbit/s under non-return-to-zero (NRZ) drive (Fig. 2e, Supplementary Fig. 5, and Supplementary Note 2). The independently measured EAM capacitance of 86 fF and a 2 V peak-to-peak voltage swing across the capacitor yield a capacitive switching energy of 86 fJ/bit (see Methods).

For phase modulation, a 50 μm DLGC active region was integrated onto the longer arm of an asymmetric MZI. We extracted the phase-shift magnitude from the spectral shift of a tracked interference minimum using $|\Delta\varphi(V)| = 2\pi|\Delta\lambda(V)|/\mathrm{FSR}$, where $\Delta\lambda(V) = \lambda_{min}(V) - \lambda_{min}(0)$ and FSR is the free spectral range. As the gate bias increased, the minimum shifted to shorter wavelengths, reflecting a decrease in the modal effective index of the DLGC-loaded arm relative to the reference arm (Fig. 2f). At 7 V, the minimum blue-shifted by 0.135 nm, corresponding to a phase shift of 0.31 rad for the measured FSR of 2.716 nm. Between 0 and 7 V, transmission at the tracked minimum rose from approximately −50 to −42 dB, indicating a change in the optical amplitude balance between the two arms. Figure 2g summarizes the extracted phase-shift magnitudes from 0 to 7 V. The secant slope over this range is 0.0446 rad/V, yielding an extrapolated $V_{\pi}L$ of 0.352 V·cm for the 50 μm DLGC active region. These results establish the device-level basis for high-speed input encoding and programmable phase control within the GSONN architecture.

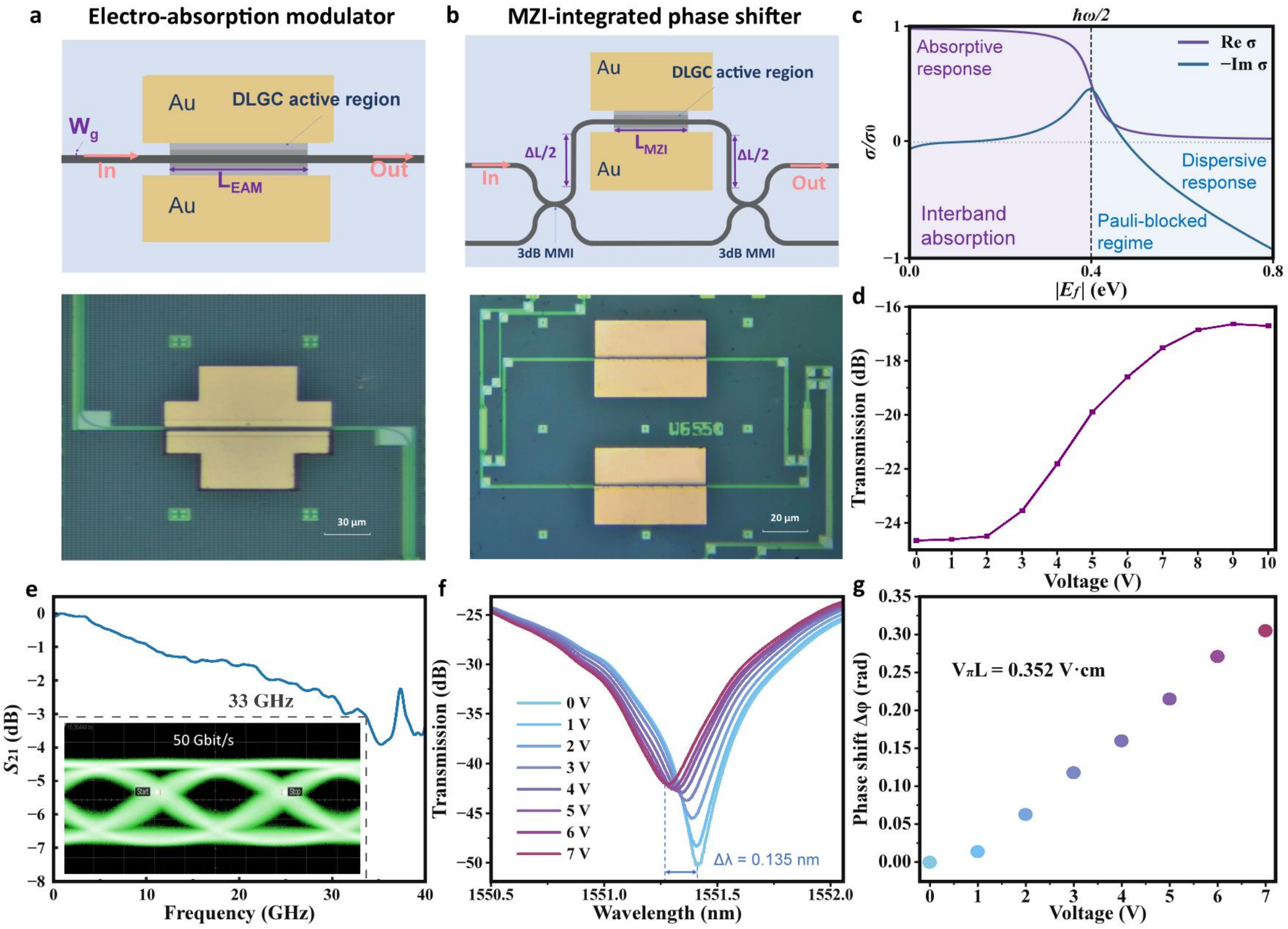

**Fig. 2. High-speed input encoding and programmable phase control. a, b.** Schematics and optical micrographs of the graphene-silicon EAM and asymmetric MZI. $W_g$, waveguide width; $L_{EAM}$ and $L_{MZI}$, DLGC interaction lengths; ΔL, MZI arm-length difference; MMI, multimode interference coupler. **c.** Real and negative imaginary parts of the normalized graphene optical sheet conductivity versus Fermi-level magnitude at 1550 nm. The dashed line indicates the Pauli-blocking threshold. **d.** EAM transmission versus

gate voltage. **e.** Small-signal electro-optic response ($S_{21}$). Inset, optical eye diagram at 50 Gbit/s. **f.** MZI transmission spectra under different gate biases. **g.** Extracted phase-shift magnitudes versus gate voltage.

## Microring-based reconfigurable optical nonlinear activation

For the nonlinear activation stage, we integrated the graphene-silicon active stack onto a silicon microring resonator (Fig. 3a). The ring has a radius of 30 μm and a DLGC interaction length of 29 μm, with inner and outer Au electrodes independently contacting the two graphene layers. Optical absorption in the graphene-loaded section heats the ring and shifts its resonance. As the resonance approaches the fixed operating wavelength, transmission decreases and the output power can fall even as the input power increases. As the resonance moves past the operating wavelength, transmission recovers and the output power rises again, producing a nonmonotonic response (Fig. 3b). We reconstructed the input-output curves by extracting the transmitted power at 1550.05 nm from spectra recorded at each input power and gate bias. The local peak-to-valley decrease in output power was approximately 10% at 0 V, 51% at 3 V, and 53% at 7 V (Fig. 3c). At 0 V, the output power dropped from 0.88 mW (at 1.71 mW input) to approximately 0.79 mW over 2.10-2.33 mW input. At 3 V, it fell from 1.50 to 0.735 mW over 2.11-2.53 mW, and at 7 V it decreased from 1.53 to 0.725 mW over 2.47-2.87 mW.

To investigate the mechanism underlying the nonlinear response, we compared the power-dependent transmission spectra of a bare silicon reference ring and the graphene-silicon microring. In the bare silicon reference ring, the resonance shifted by 0.012 nm, from 1549.49 to 1549.50 nm, as the input power increased from 0.02 to 4.21 mW, and the extinction ratio ranged from 27 to 30 dB (Fig. 3d). At 0 V and an input power of 0.14 mW, the graphene-silicon microring exhibited an FSR of 3.01 nm, an extinction ratio of 3.1 dB, and a linewidth of 0.24 nm. Increasing the input power to 3.85 mW shifted the resonance minimum from 1549.89 to 1550.13 nm, a red shift of 0.24 nm accompanied by increased spectral asymmetry (Fig. 3e). A linear fit over 0.14-2.33 mW yielded a tuning slope of 0.072 nm/mW. The larger red shift and spectral asymmetry support a photothermal interpretation. Optical absorption heats the resonator, increasing its optical path length through the positive thermo-optic response of silicon[55,56]. At input powers of 3.50 and 3.85 mW, transmission recovered abruptly on the long-wavelength side of the resonance, characteristic of photothermal feedback during a forward wavelength sweep[55,56].

Gate bias changes the resonance position and line shape, while the operating wavelength determines where the spectra are sampled. In the lowest-power spectra, the linewidth narrowed from 0.24 nm at 0 V to 0.18 nm at 3 V and 0.17 nm at 7 V, with corresponding extinction ratios of 3.1, 5.0, and 4.7 dB (Supplementary Fig. 6). The resonance minimum shifted from 1549.89 nm at 0 V to 1549.84 nm at 3 V and then to 1549.87 nm at 7 V. The corresponding initial detunings relative to the operating wavelength of 1550.05 nm were calculated from the unrounded resonance minima to be 0.165, 0.210, and 0.185 nm. At 0 V, curves reconstructed across 1549.80-1550.15 nm ranged from nearly monotonic to strongly nonmonotonic (Fig. 3f). Combining three gate biases (0, 3, and 7 V) with three operating wavelengths (1550.00, 1550.05, and 1550.08 nm) yields at least nine reconstructed activation responses from the same microring (Fig. 3c and Supplementary Fig. 7), illustrating two degrees of freedom for tuning the nonlinear response.

We next characterized the transient response of the graphene-silicon microring activation device under pulsed optical excitation. Optical pulses at 1550.31 nm with a nominal duration of 100 ns and a repetition rate of 1 MHz were applied to the microring. As shown in Fig. 3g, the output waveforms closely followed the temporal profile of the input pulses under different gate biases, maintaining well-defined rising and falling edges without pronounced distortion or trailing. The baseline-corrected output amplitude decreased to approximately 86% of its zero-bias value at 3 V and further to 50% at 7 V, while the overall temporal profile remained largely unchanged. The electrical tunability observed under continuous-wave excitation was therefore retained under pulsed operation.

The transient response was further characterized by measuring the rise and fall times of the input and output pulses. The input pulses exhibited a rise time of 7.2 ns and a fall time of 8.1 ns. At gate biases of 0, 3, and 7 V, the output rise times were 19.9, 19.4, and 29.7 ns, while the corresponding fall times were 20.9, 19.4, and 23.7 ns. The rise and fall times were comparable at 0 and 3 V, whereas a longer rising transition was observed at 7 V, indicating a bias-dependent asymmetry in the measured transient response. Despite the differences in edge transition times, the output pulses largely preserved the temporal width of the input pulses. Compared with previously reported graphene-assisted silicon microring resonators based on thermo-optic switching, which exhibited rise and fall times of 0.2 and 1.5 μs[71], our device demonstrated shorter measured output transition times. These nanosecond-scale transitions highlight the suitability of the graphene-silicon microring as a reconfigurable activation element in optical neural networks.

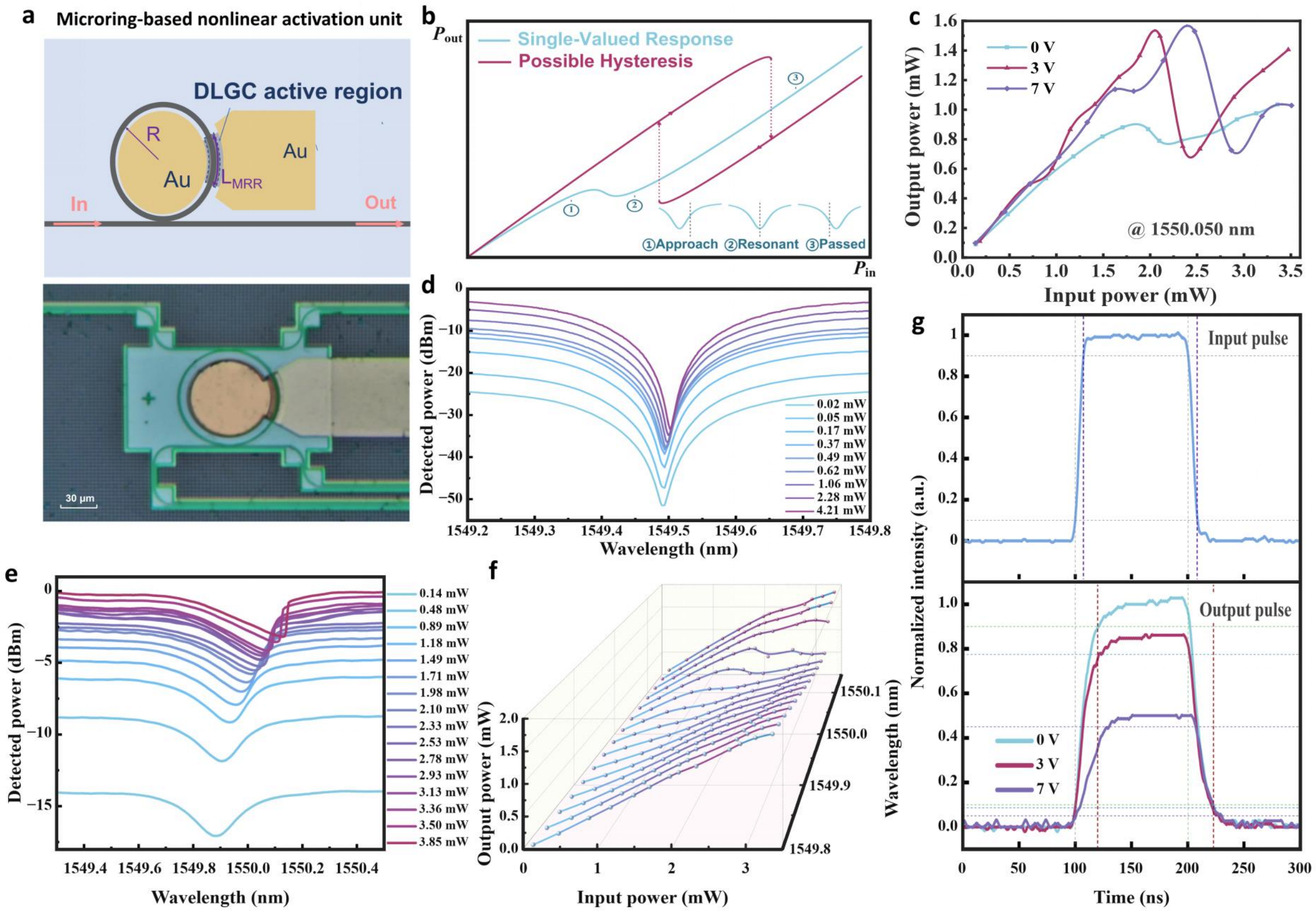

**Fig. 3. Microring-based reconfigurable optical nonlinear activation.** **a.** Schematic and optical micrograph of the graphene-silicon microring. R, microring radius; $L_{MRR}$, DLGC interaction length. **b.** Schematic of nonlinear transmission induced by photothermal detuning. **c.** Reconstructed nonlinear activation responses at 1550.05 nm under different gate biases, with solid curves showing spline interpolation. **d, e.** Detected optical power spectra of the bare silicon reference ring (0.02-4.21 mW) and the graphene-silicon microring at 0 V (0.14-3.85 mW). **f.** Nonlinear activation responses reconstructed at 0 V for selected operating wavelengths across 1549.80-1550.15 nm. **g.** Input reference pulse and output pulses under different gate biases. Dashed lines indicate the 10% and 90% amplitude references and selected edge crossings.

## Neural network evaluation for image classification and object detection

To demonstrate the neural-network computing capabilities of the GSONN architecture, we conducted experiments using two established benchmark datasets, CIFAR-10 for image classification (Fig. 4a,b) and COCO for object detection (Fig. 4c,d). Activation functions were derived from the microring input-output curves reconstructed at 1550.05 nm under gate biases of 0, 3, and 7 V (Fig. 3c and Supplementary Fig. 8a). For each bias, we independently normalized the input and output powers to [0, 1] using the ranges in Supplementary Table 1 and fitted the resulting response with a fourth-order polynomial, obtaining a normalized root-mean-square error (RMSE) of 0.0383 for the 0 V activation used in the network, equivalent to 4.71 bits (Supplementary Note 3.1). Within each configuration, the same activation function was applied at all selected sites and held fixed throughout training (Methods, Supplementary Note 3, and Supplementary Table 2).

Image classification performance was evaluated on the CIFAR-10 dataset[68], with representative samples shown in Fig. 4a. For the unconstrained models, inputs outside the normalized measurement interval were evaluated using numerical extensions of the fitted responses (Supplementary Notes 3.2 and 4.1). In the classifier with unconstrained square weight matrices, the rectified linear unit (ReLU) reference reached a peak test accuracy of 84.56% over 50 epochs. Among the microring configurations, the 0 V model achieved the highest peak accuracy of 84.16%, followed by the 7 V and 3 V models at 82.29% and 81.23%, respectively (Fig. 4b). For real orthogonal square matrices, the ranking changed, and the 7 V model achieved the highest peak accuracy of 83.48% among the microring configurations (Supplementary Fig. 9). A fully linearized control reached a peak accuracy of 38.92% (see Methods). Test accuracies at epoch 50 for the unconstrained configurations are also listed in Supplementary Table 3. The confusion matrices provide a class-level comparison of the predictions for each CIFAR-10 configuration at its peak test accuracy (Fig. 4e). Figure 4f illustrates the classification architecture, with microring-derived activations applied to the three hidden layers of the fully connected head.

Beyond image classification, we evaluated object detection performance using YOLOv5m. All configurations were initialized from the same COCO-pretrained YOLOv5m checkpoint[69] and fine-tuned for 30 epochs on COCO128 (Fig. 4c). The final-epoch checkpoints were evaluated on the same 1,000 COCO val2017 images[70] used for validation during fine-tuning. The microring configurations achieved mAP@0.5 values of 0.519, 0.552, and 0.498 at 0, 3, and 7 V, respectively, compared with 0.609 for the sigmoid linear unit (SiLU) reference (Fig. 4d). Among the microring configurations, the 3 V model achieved the highest recall (0.517, precision 0.557), whereas the 7 V model achieved the highest precision (0.870, recall 0.207). The 0 V model achieved a precision of 0.777 and a recall of 0.295, and the SiLU reference achieved a precision of 0.673 and a recall of 0.579. Two control configurations used identity mappings at the three inserted activation sites and replaced max pooling with average pooling in the fast spatial pyramid pooling (SPPF) module. With the output activations of the cross-stage partial bottleneck (C3) blocks retained, the control achieved 0.553 mAP@0.5 and 0.341 mAP@0.5:0.95, matching the 3 V result on the latter metric after rounding. Further replacing the output activations of eight C3 blocks reduced mAP@0.5 to 0.317 (Supplementary Table 3).

Representative object detection results for five configurations on the Ultralytics YOLOv5 example image (bus.jpg) are shown in Fig. 4g. Only the SiLU reference detected the traffic light, whereas the 0 V and 3 V models detected the bus that the 7 V model missed. The YOLOv5m architecture comprises three detection branches (P3, P4, and P5), as shown in Fig. 4h. A channel-mixing module was inserted immediately before the detection head in each branch, applying a square linear transformation across channels, followed by batch normalization and the fitted activation or SiLU. The original activations elsewhere in the network were retained (see Methods). These results support the applicability of the proposed graphene-silicon photonic neural network architecture to diverse computational tasks and highlight the flexibility afforded by electrically tunable nonlinear activation.

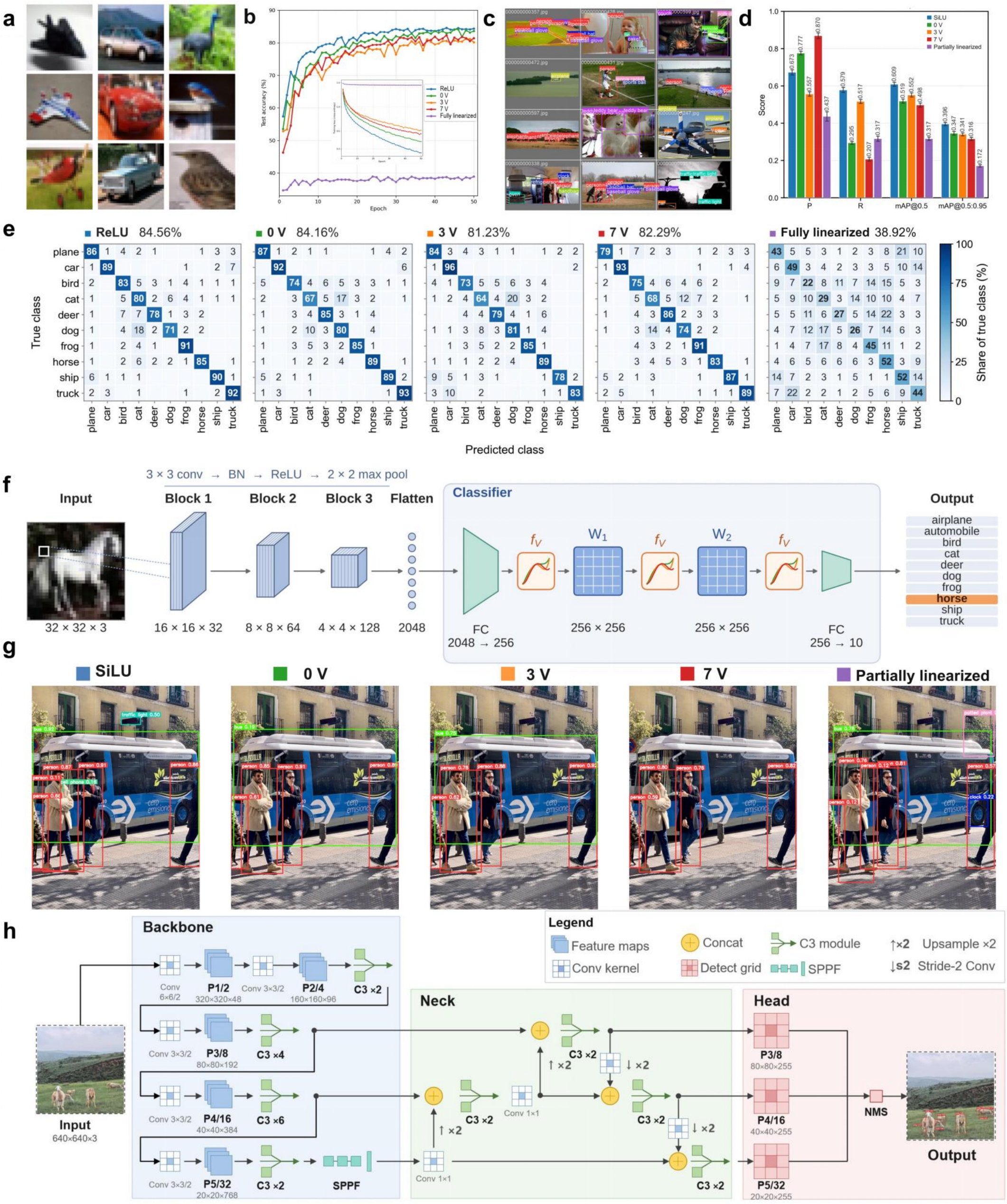

**Fig. 4. Neural network performance in image classification and object detection. a.** Representative CIFAR-10 samples. **b.** Test accuracy over 50 training epochs. Inset, corresponding training loss. **c.** Representative COCO128 training samples. **d.** YOLOv5m detection performance on 1,000 COCO val2017 images. Error bars indicate one standard deviation across 300 image-level bootstrap resamples. P, precision; R, recall. **e.** CIFAR-10 confusion matrices at peak test accuracy. **f.** Classification network architecture showing the three sites incorporating microring-derived activation functions. **g.** Qualitative detections on the Ultralytics YOLOv5 demonstration image (bus.jpg). **h.** Baseline YOLOv5m architecture illustrating the backbone, neck, and three detection branches. “Fully linearized” denotes the classification control in b and e, and “Partially linearized” denotes the detection control in d and g. BN, batch normalization; NMS, non-maximum suppression.

## Scaling potential of the GSONN architecture

We developed reference layouts for $N = 4$, 8, 16, and 24 channels (Fig. 5a) and used device-informed models to estimate circuit footprint, nominal arithmetic throughput, static weight-holding power, and energy efficiency. Each layout contains $N$ graphene EAMs, an $N \times N$ Reck interferometer mesh with $N(N - 1)/2$ MZI cells, and $N$ microring activation units. In the four-channel layout, the three stages occupy an effective computing region measuring 5.36 mm × 1.43 mm. The MZI mesh extends 3.29 mm along the propagation direction and spans the full 1.43 mm width. As $N$ increases, the input and activation stages retain their lengths, while the MZI mesh length grows in proportion to the Reck mesh depth and the circuit width scales linearly with $N$. At $N = 24$, the projected dimensions are 31.68 mm × 8.58 mm (Supplementary Note 5.4). The nominal arithmetic throughput of the linear core scales quadratically with channel count as $T_{lin} = 2N^2 \times f_v$, where $f_v$ is the vector-update rate and each multiply-accumulate counts as two operations. At a vector-update rate of 50 GHz assumed on the basis of the demonstrated 50 Gbit/s NRZ modulation, the throughput rises from 1.6 TOPS at $N = 4$ to 57.6 TOPS at $N = 24$ (Fig. 5b), with a further projection of 409.6 TOPS for a 64 × 64 configuration.

Figure 5c compares the estimated static weight-holding power of the MZI mesh. For the six internal phase settings of the real orthogonal transformation $T_1$, the quadratic graphene model gives a total static weight-holding power of 6.58 μW, corresponding to an average of approximately 1.1 μW per MZI cell. Using the same phase settings and a reported power of 24.77 mW for a $\pi$ phase shift[31], the thermo-optic model gives 68.6 mW. Scaling these values according to the number of MZI cells gives graphene-based static holding powers of 131.6 μW and 302.7 μW at $N = 16$ and $N = 24$, respectively, compared with 1.37 W and 3.16 W for thermo-optic phase control (Supplementary Note 5.4). Under an electrical power budget of 169 mW, the four-channel linear core has an energy efficiency of 9.46 TOPS/W (Supplementary Note 5). As the channel count increases, input-modulator and peripheral powers scale linearly with N, whereas the laser power budget accounts for both the number of input channels and the additional path loss. To test sensitivity to optical loss, we evaluated losses of 0, 0.1, 0.3, and 1 dB per MZI cell, applying each value to the extra cells along the longest optical path relative to the $4 \times 4$ reference (Supplementary Note 5.4). With 0.1 dB additional loss per MZI cell, the projected energy efficiencies are 26.34 TOPS/W at $N = 16$ and 29.96 TOPS/W at $N = 24$, with corresponding power budgets of 0.972 and 1.923 W (Fig. 5d). As the architecture scales, minimizing optical loss per MZI cell is critical to limiting laser power consumption and maintaining high energy efficiency. The corresponding photonic-circuit implementation, including phase-controlled linear transformations, interstage optical-power matching, and optical realization of nonlinear activation functions, is described in Supplementary Note 6.

Figure 5e compares the proposed GSONN architecture with other integrated photonic computing architectures in terms of on-chip computational functions, static weight-holding power, and energy efficiency. The comparison encompasses linear processors with different combinations of input encoding and weight control[4,72,73], as well as architectures incorporating nonlinear activation through optical-electrical-optical (O-E-O) conversion[17,20]. GSONN brings input encoding, programmable phase control, and nonlinear activation together on a single silicon chip, with activation implemented directly in the optical domain. The static weight-holding power reported for the linear-processing stages of other architectures is in the milliwatt range[4,72,73], whereas GSONN achieves microwatt-level static weight-holding power. This low holding-power requirement reduces the power overhead associated with maintaining programmed weights and facilitates the scaling of interferometric meshes. The energy efficiency of the $4 \times 4$ GSONN configuration compares favorably with those of several reported linear-processing architectures[4,72,73] and exceeds that of the compared O-E-O-based architectures[17,20]. By combining low-static-power programmable weight control with on-chip optical nonlinear activation, GSONN provides a potential route toward larger-scale optical neural networks while maintaining competitive projected energy efficiency (Supplementary Note 7).

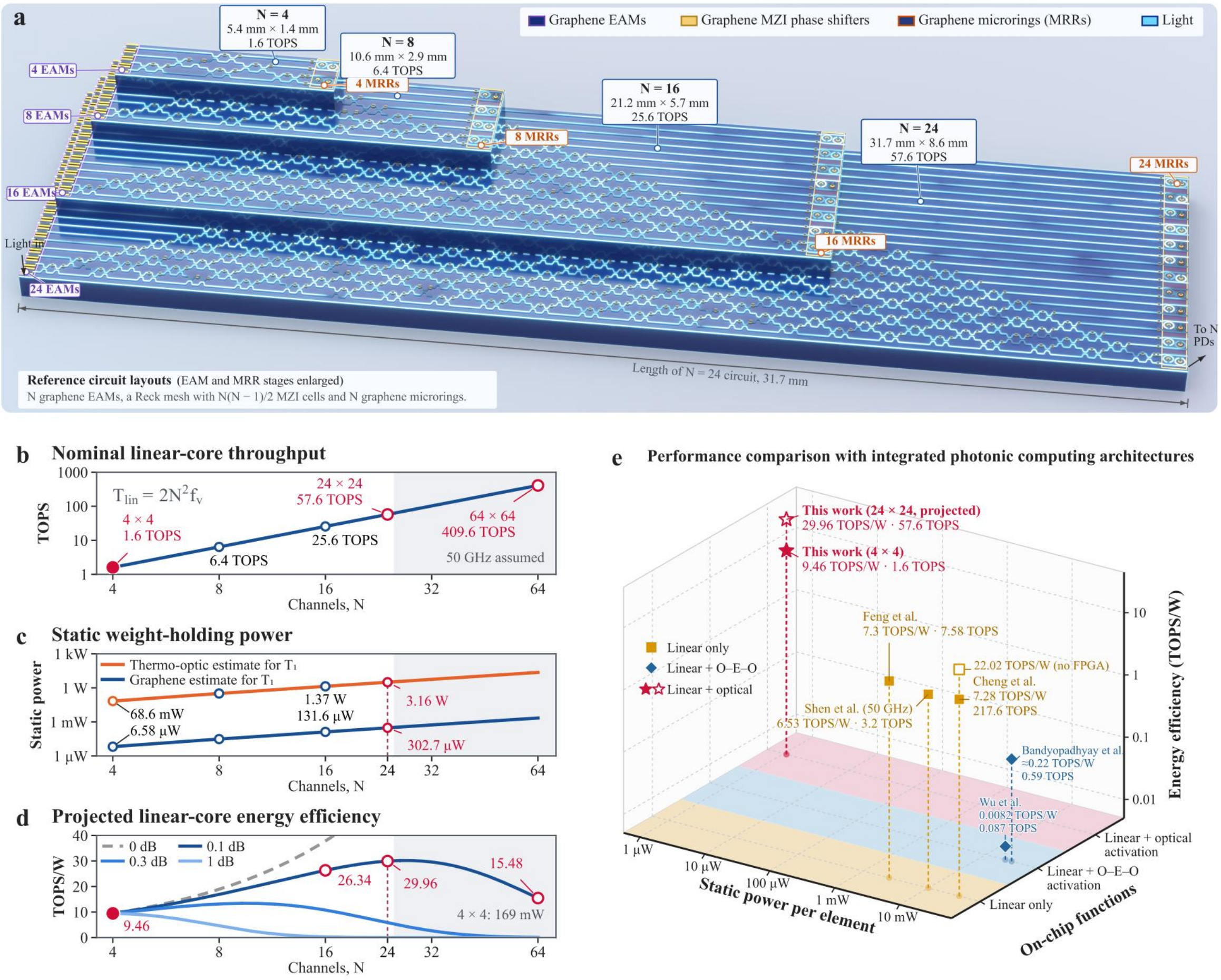

**Fig. 5. Scaling potential of the GSONN architecture.** **a.** Reference layouts for N = 4, 8, 16, and 24 channels, comprising input encoding, linear transformation, and nonlinear activation stages. PD, photodetector. **b.** Linear-core throughput at a vector rate of 50 GHz. **c.** Estimated static weight-holding power for graphene-based and thermo-optic phase control. **d.** Projected linear-core energy efficiency under different additional optical losses per MZI cell. Shaded regions in b-d indicate circuit lengths exceeding the assumed 33 mm layout limit (N ≈ 25). The dashed zero-loss curve extends beyond the plotting range in d. **e.** Comparison of integrated photonic computing architectures in terms of static power per element, on-chip computational functions, and energy efficiency[4,17,20,72,73]. Throughput values are annotated next to the corresponding data points.

# Discussion

The GSONN architecture integrates high-speed input encoding, programmable linear transformation, and reconfigurable optical nonlinear activation on a single silicon photonic chip (Fig. 1 and Supplementary Fig. 1). These computational functions are realized through distinct silicon photonic geometries employing a common DLGC design and fabricated using the same graphene integration process. Gate-controlled absorption provides input encoding, gate-controlled dispersion supports programmable phase control, and resonant photothermal detuning gives rise to the nonlinear activation response. The experimental characterization of these three device functionalities demonstrates their suitability for the fabricated four-channel circuit.

Beyond their functional integration, the constituent devices exhibit competitive performance compared with previously reported devices (Supplementary Note 7 and Supplementary Tables 4-6). The straight-waveguide EAM combines an 8 dB static modulation depth and a capacitive switching energy of 86 fJ/bit with a 33 GHz electro-optic bandwidth and an open eye diagram at 50 Gbit/s, comparing favorably with other graphene-silicon modulators (Supplementary Table 4). For programmable phase control, the graphene-silicon phase shifter achieves an extrapolated $V_{\pi}L$ of 0.352 V·cm with an active-region length of only 50 μm, offering a more compact design while maintaining phase-shifting efficiency comparable to that of previously reported graphene devices (Supplementary Table 5). For optical nonlinear activation, gate voltage and operating wavelength provide two degrees of freedom for tuning, yielding at least nine reconstructed activation responses from a single microring (Supplementary Table 6). The microring enables all-optical nonlinear activation under continuous-wave excitation, with electrical tunability at a fixed operating wavelength. Neural-network experiments yielded a peak CIFAR-10 test accuracy of 84.16% and an

mAP@0.5 of 0.552 for YOLOv5m on a 1,000-image COCO val2017 subset, demonstrating applicability to both image classification and object detection.

At the architecture level, the estimated static weight-holding power averages approximately 1.1 μW per MZI cell for the reference transformation $T_1$. For identical phase settings in the $4 \times 4$ mesh, the estimated static weight-holding power is approximately four orders of magnitude lower than that of thermo-optic phase control (Fig. 5c). Scaling the linear core from $4 \times 4$ to $24 \times 24$ at the assumed vector-update rate of 50 GHz increases throughput from 1.6 to 57.6 TOPS and energy efficiency from 9.46 to 29.96 TOPS/W, with an additional optical loss of 0.1 dB per MZI cell. Compared with other integrated photonic computing architectures, the GSONN architecture combines substantially reduced static weight-holding power relative to thermo-optically tuned networks with competitive linear-core energy efficiency (Fig. 5e and Supplementary Table 7).

Together, these results demonstrate the potential of monolithic graphene-silicon photonics to combine high-speed input encoding, low-power programmable phase control, and electrically tunable nonlinear activation within a unified hardware architecture. By simplifying the integration of diverse computational functions, this work paves the way for scalable and energy-efficient optical neural networks on silicon.

# Methods

## Device fabrication

The GSONN circuits were fabricated on silicon-on-insulator substrates with a 220-nm silicon device layer and a 2-μm buried oxide. Photolithography and dry etching defined silicon waveguides with a nominal width of 500 nm. After chemical-mechanical polishing of the upper silica cladding, a 10-nm-thick benzocyclobutene layer was spin-coated before graphene transfer. The lower graphene monolayer, grown by chemical vapor deposition, was transferred onto the photonic structures using an Au support film, which was then patterned into contacts by photolithography and wet etching. A separate lithography step and oxygen plasma etching defined the graphene active region. A 30-nm-thick $HfO_2$ dielectric was then deposited by plasma-enhanced atomic layer deposition, after which the upper graphene monolayer was transferred and patterned using the same sequence. Separate 200-nm-thick Au electrodes provided independent electrical contacts to the two graphene layers. Additional details of device fabrication and structural characterization are provided in Supplementary Note 1 and Supplementary Figs. 1-4.

## Device characterization

The optical and electro-optic measurement setups are shown in Supplementary Fig. 5 and described in detail in Supplementary Note 2. Transmission spectra of the EAM were recorded using a tunable laser, a polarization controller, and an optical power meter, with the gate bias supplied by a source meter. The device capacitance was measured using a semiconductor parameter analyzer. The small-signal electro-optic response was characterized using a vector network analyzer (VNA) in conjunction with a bias tee, a ground-signal probe, and a high-speed photodetector. For eye-diagram measurements, an NRZ pseudorandom binary sequence (PRBS15) with a peak-to-peak voltage swing of 2 V was generated by an arbitrary waveform generator, amplified by a microwave amplifier, and combined with a 5 V d.c. bias through a bias tee. The resulting electrical signal was applied to the EAM via a high-speed ground-signal probe, and the modulated optical signal was recorded using a sampling oscilloscope to obtain the eye diagrams (Supplementary Notes 2.1 and 2.2).

The phase response of the asymmetric MZI was characterized by tracking the same transmission minimum across gate biases. The measured FSR was used to convert the wavelength shifts into phase shifts, and the half-wave voltage-length product was extrapolated from the secant slope over the 0-7 V bias range (Supplementary Note 2.3).

The nonlinear response of the microring was characterized through power-dependent transmission spectra and optical pulse measurements. Transmission spectra were acquired by sweeping the laser from shorter to longer wavelengths, with the incident optical power controlled by a variable optical attenuator. On-chip optical powers were estimated by accounting for the measured coupling efficiency of 0.38 at both the input and output grating couplers. For the optical pulse measurements, continuous-wave light was carved into pulses using an external electro-optic intensity modulator. At gate biases of 0, 3 and 7 V, the reference and microring output pulses were recorded simultaneously on the same oscilloscope through separate detection paths. After baseline correction, the output pulse amplitudes were normalized to the zero-bias output amplitude. Rise and fall times were defined as the intervals from 10% to 90% on the rising edge and from 90% to 10% on the falling edge (Supplementary Note 2.4).

## Neural network training and evaluation

The normalized microring responses were fitted by unweighted least squares. For inputs outside $[0, 1]$, the signed deviation from the nearest endpoint was multiplied by 0.1 and added back to that endpoint. The resulting polynomial argument was clipped to $[-0.3, 1.3]$. The polynomial coefficients and input-conditioning parameters were held fixed during network optimization (Supplementary Note 3 and Supplementary Tables 1 and 2).

The CIFAR-10 classifier comprised three convolutional blocks and a fully connected head mapping 2,048 flattened features through three 256-unit hidden layers to 10 class scores. The two square weight matrices were either unconstrained or constrained to be orthogonal. In the fully linearized control, all backbone and head activations were replaced by identity mappings, and max pooling was replaced by average pooling. Each configuration was trained once for 50 epochs, with the random seed set to 0 after model initialization. Test accuracy was recorded after each epoch, and both the peak and final-epoch values are reported in Supplementary Table 3. Detailed network configurations and training settings are provided in Supplementary Note 4.1.

All YOLOv5m configurations were fine-tuned once for 30 epochs with random seed 0. Performance was evaluated using the final-epoch checkpoints, with precision, recall, mAP@0.5, and mAP@0.5:0.95 reported in Supplementary Table 3. Statistical variability was assessed through 300 image-level bootstrap resamples for each fixed checkpoint, with 1,000 images drawn with replacement per resample. Error bars represent one standard deviation across the resamples. Details of the network modifications, detection controls, training settings, and evaluation protocol are provided in Supplementary Note 4.2.

## Computing-performance estimation

The electrical power budget comprised input-modulator switching, laser electrical input, peripheral electronics, and static weight-holding power. Under the binary switching model, the input-modulator power was calculated as $P_{mod} = N_{in} \times E_{bit} \times f_v$. The four-channel reference assumed a laser optical output of 20 mW and a wall-plug efficiency of 20%. Linear-core energy efficiency was calculated by dividing the nominal arithmetic throughput by the total electrical power budget, excluding the optical power required for microring activation (Supplementary Note 5.2).

For larger meshes, the reference laser power was adjusted by a factor of $N/4$ to account for the number of input channels and further corrected for additional optical loss along the longest optical path. Detailed power-budget calculations and scaling models are provided in Supplementary Note 5.4.

## Acknowledgments

We acknowledge funding from the National Natural Science Foundation of China (62375051) and the Leading-Edge Technology Program of the Jiangsu Natural Science Foundation (BG2024017, BF2026023).

## Author contributions

J. Wang, Y. W. and Z. Cheng conceived the study. T. W. and H. G. designed the devices, performed the optical and electrical characterization, including the high-speed modulation measurements, and conducted the numerical simulations. Z. Cao fabricated the devices. Z. Z. led the neural-network training. W. C. and J. Wu contributed to the study conception and neural-network training. T. W. and H. G. analyzed the data and wrote the manuscript. T. W., Z. Cao and Z. Z. contributed equally to this work. All authors reviewed and approved the manuscript.

## Competing interests

J. Wang is the founder of Luniere. The remaining authors declare no competing interests.

## Data availability

The optical and electrical characterization data, activation-fit data, and neural-network evaluation results are available from the corresponding authors upon reasonable request. The CIFAR-10 dataset[68], the COCO128 subset[69] and the COCO val2017 images[70] are publicly available.

# Code availability

The custom scripts for activation fitting, neural-network training, and evaluation are available from the corresponding authors upon reasonable request. The object-detection implementation is based on the Ultralytics YOLOv5 framework[69].

# References

1 Fu, T. et al. Optical neural networks: progress and challenges. *Light Sci. Appl.* **13,** 263 (2024).

2 Reck, M., Zeilinger, A., Bernstein, H. J. & Bertani, P. Experimental realization of any discrete unitary operator. *Phys. Rev. Lett.* **73,** 58-61 (1994).

3 Clements, W. R., Humphreys, P. C., Metcalf, B. J., Kolthammer, W. S. & Walmsley, I. A. Optimal design for universal multiport interferometers. *Optica* **3,** 1460-1465 (2016).

4 Shen, Y. et al. Deep learning with coherent nanophotonic circuits. *Nat. Photonics* **11,** 441-446 (2017).

5 Xie, Y. et al. Complex-valued matrix-vector multiplication using a scalable coherent photonic processor. *Sci. Adv.* **11,** eads7475 (2025).

6 Zhang, H. et al. An optical neural chip for implementing complex-valued neural network. *Nat. Commun.* **12,** 457 (2021).

7 Moralis-Pegios, M., Giamougiannis, G., Tsakyridis, A., Lazovsky, D. & Pleros, N. Perfect linear optics using silicon photonics. *Nat. Commun.* **15,** 5468 (2024).

8 Mourgias-Alexandris, G. et al. Noise-resilient and high-speed deep learning with coherent silicon photonics. *Nat. Commun.* **13,** 5572 (2022).

9 Tait, A. N. et al. Neuromorphic photonic networks using silicon photonic weight banks. *Sci. Rep.* **7,** 7430 (2017).

10 Feldmann, J. et al. Parallel convolutional processing using an integrated photonic tensor core. *Nature* **589,** 52-58 (2021).

11 Dong, B. et al. Partial coherence enhances parallelized photonic computing. *Nature* **632,** 55-62 (2024).

12 Bai, B. et al. Microcomb-based integrated photonic processing unit. *Nat. Commun.* **14,** 66 (2023).

13 Dong, B. et al. Higher-dimensional processing using a photonic tensor core with continuous-time data. *Nat. Photonics* **17,** 1080-1088 (2023).

14 Xu, X. et al. 11 TOPS photonic convolutional accelerator for optical neural networks. *Nature* **589,** 44-51 (2021).

15 Fu, T. et al. Photonic machine learning with on-chip diffractive optics. *Nat. Commun.* **14,** 70 (2023).

16 Pai, S. et al. Experimentally realized in situ backpropagation for deep learning in photonic neural networks. *Science* **380,** 398-404 (2023).

17 Bandyopadhyay, S. et al. Single-chip photonic deep neural network with forward-only training. *Nat. Photonics* **18,** 1335-1343 (2024).

18 Xue, Z. et al. Fully forward mode training for optical neural networks. *Nature* **632,** 280-286 (2024).

19 Ashtiani, F., Geers, A. J. & Aflatouni, F. An on-chip photonic deep neural network for image classification. *Nature* **606,** 501-506 (2022).

20 Wu, B. et al. Scaling up for end-to-end on-chip photonic neural network inference. *Light Sci. Appl.* **14,** 328 (2025).

21 Xu, Z. et al. Large-scale photonic chiplet Taichi empowers 160-TOPS/W artificial general intelligence. *Science* **384,** 202-209 (2024).

22 Hua, S. et al. An integrated large-scale photonic accelerator with ultralow latency. *Nature* **640,** 361-367 (2025).

23 Ahmed, S. R. et al. Universal photonic artificial intelligence acceleration. *Nature* **640,** 368-374 (2025).

24 Reed, G. T., Mashanovich, G., Gardes, F. Y. & Thomson, D. J. Silicon optical modulators. *Nat. Photonics* **4,** 518-526 (2010).

25 Wang, C. et al. Integrated lithium niobate electro-optic modulators operating at CMOS-compatible voltages. *Nature* **562,** 101-104 (2018).

26 Hu, Y. et al. Integrated lithium niobate photonic computing circuit based on efficient and high-speed electro-optic conversion. *Nat. Commun.* **16,** 8178 (2025).

27 Feng, H. et al. Integrated lithium niobate microwave photonic processing engine. *Nature* **627,** 80-87 (2024).

28 Shekhar, S. et al. Roadmapping the next generation of silicon photonics. *Nat. Commun.* **15,** 751 (2024).

29 Abel, S. et al. Large Pockels effect in micro- and nanostructured barium titanate integrated on silicon. *Nat. Mater.* **18,** 42-47 (2019).

30 Kim, D. U. et al. Programmable photonic arrays based on microelectromechanical elements with femtowatt-level standby power consumption. *Nat. Photonics* **17,** 1089-1096 (2023).

31 Harris, N. C. et al. Efficient, compact and low loss thermo-optic phase shifter in silicon. *Opt. Express* **22,** 10487-10493 (2014).

32 Ríos, C. et al. Integrated all-photonic non-volatile multi-level memory. *Nat. Photonics* **9,** 725-732 (2015).

33 Fang, Z. et al. Ultra-low-energy programmable non-volatile silicon photonics based on phase-change materials with graphene heaters. *Nat. Nanotechnol.* **17,** 842-848 (2022).

34 Teo, T. Y. et al. Programmable chalcogenide-based all-optical deep neural networks. *Nanophotonics* **11,** 4073-4088 (2022).

35 Tait, A. N. et al. Silicon photonic modulator neuron. *Phys. Rev. Appl.* **11,** 064043 (2019).

36 Williamson, I. A. D. et al. Reprogrammable electro-optic nonlinear activation functions for optical neural networks. *IEEE J. Sel. Top. Quantum Electron.* **26,** 7700412 (2020).

37 Benedikovic, D. et al. Comprehensive study on chip-integrated germanium PIN photodetectors for energy-efficient silicon interconnects. *IEEE J. Quantum Electron.* **56,** 8400409 (2020).

38 Shi, Y. et al. Nonlinear germanium-silicon photodiode for activation and monitoring in photonic neuromorphic networks. *Nat. Commun.* **13,** 6048 (2022).

39 Xu, Z. et al. Reconfigurable nonlinear photonic activation function for photonic neural network based on non-volatile opto-resistive RAM switch. *Light Sci. Appl.* **11,** 288 (2022).

40 Chen, C. et al. Ultra-broadband all-optical nonlinear activation function enabled by $MoTe_2$/optical waveguide integrated devices. *Nat. Commun.* **15,** 9047 (2024).

41 Feldmann, J., Youngblood, N., Wright, C. D., Bhaskaran, H. & Pernice, W. H. P. All-optical spiking neurosynaptic networks with self-learning capabilities. *Nature* **569,** 208-214 (2019).

42 Bonaccorso, F., Sun, Z., Hasan, T. & Ferrari, A. C. Graphene photonics and optoelectronics. *Nat. Photonics* **4,** 611-622 (2010).

43 Falkovsky, L. A. Optical properties of graphene. *J. Phys. Conf. Ser.* **129,** 012004 (2008).

44 Li, Z. Q. et al. Dirac charge dynamics in graphene by infrared spectroscopy. *Nat. Phys.* **4,** 532-535 (2008).

45 Wang, F. et al. Gate-variable optical transitions in graphene. *Science* **320,** 206-209 (2008).

46 Liu, M. et al. A graphene-based broadband optical modulator. *Nature* **474,** 64-67 (2011).

47 Phare, C. T., Lee, Y.-H. D., Cardenas, J. & Lipson, M. Graphene electro-optic modulator with 30 GHz bandwidth. *Nat. Photonics* **9,** 511-514 (2015).

48 Liu, M., Yin, X. & Zhang, X. Double-layer graphene optical modulator. *Nano Lett.* **12,** 1482-1485 (2012).

49 Giambra, M. A. et al. High-speed double layer graphene electro-absorption modulator on SOI waveguide. *Opt. Express* **27,** 20145-20155 (2019).

50 Sorianello, V. et al. Graphene-silicon phase modulators with gigahertz bandwidth. *Nat. Photonics* **12,** 40-44 (2018).

51 Mohsin, M. et al. Experimental verification of electro-refractive phase modulation in graphene. *Sci. Rep.* **5,** 10967 (2015).

52 Shu, H. et al. Significantly high modulation efficiency of compact graphene modulator based on silicon waveguide. *Sci. Rep.* **8,** 991 (2018).

53 Watson, H. F. Y. et al. Graphene phase modulators operating in the transparency regime. *ACS Nano* **18,** 30269-30282 (2024).

54 Schuler, S. et al. High-responsivity graphene photodetectors integrated on silicon microring resonators. *Nat. Commun.* **12**, 3733 (2021).

55 Almeida, V. R. & Lipson, M. Optical bistability on a silicon chip. *Opt. Lett.* **29,** 2387-2389 (2004).

56 Wang, M., Perez-Morelo, D. J. & Aksyuk, V. A. Using thermo-optical nonlinearity to robustly separate absorption and radiation losses in nanophotonic resonators. *Opt. Express* **29,** 6967-6979 (2021).

57 Bao, Q. et al. Atomic-layer graphene as a saturable absorber for ultrafast pulsed lasers. *Adv. Funct. Mater.* **19,** 3077-3083 (2009).

58 Jiang, T. et al. Gate-tunable third-order nonlinear optical response of massless Dirac fermions in graphene. *Nat. Photonics* **12,** 430-436 (2018).

59 Soavi, G. et al. Broadband, electrically tunable third-harmonic generation in graphene. *Nat. Nanotechnol.* **13,** 583-588 (2018).

60 Zhong, C. et al. Graphene/silicon heterojunction for reconfigurable phase-relevant activation function in coherent optical neural networks. *Nat. Commun.* **14,** 6939 (2023).

61 Guan, H., Cheng, W., Wu, J. & Wang, J. Graphene microring modulator for activation functions in optical neural networks. In *Frontiers in Optics + Laser Science 2025*, paper JTu5A.45 (Optica Publishing Group, 2025). https://doi.org/10.1364/FIO.2025.JTu5A.45.

62 Zhou, Z. et al. Ultrafast silicon/graphene optical nonlinear activator for neuromorphic computing. *Adv. Opt. Mater.* **12,** 2401686 (2024).

63 Liu, R. et al. Femto-joule threshold reconfigurable all-optical nonlinear activators for picosecond pulsed optical neural networks. *Light Sci. Appl.* **15,** 128 (2026).

64 Jha, A., Huang, C., Peng, H.-T., Shastri, B. J. & Prucnal, P. R. Photonic spiking neural networks and graphene-on-silicon spiking neurons. *J. Lightwave Technol.* **40,** 2901-2914 (2022).

65 Giambra, M. A. et al. Wafer-scale integration of graphene-based photonic devices. *ACS Nano* **15,** 3171-3187 (2021).

66 Neumaier, D., Pindl, S. & Lemme, M. C. Integrating graphene into semiconductor fabrication lines. *Nat. Mater.* **18,** 525-529 (2019).

67 Akinwande, D. et al. Graphene and two-dimensional materials for silicon technology. *Nature* **573,** 507-518 (2019).

68 Krizhevsky, A. Learning multiple layers of features from tiny images. Technical report (University of Toronto, 2009).

69 Jocher, G. Ultralytics YOLOv5. Zenodo https://doi.org/10.5281/zenodo.3908559 (2020).

70 Lin, T.-Y. et al. Microsoft COCO: common objects in context. In *Computer Vision - ECCV 2014* (eds Fleet, D., Pajdla, T., Schiele, B. & Tuytelaars, T.) 740-755 (Springer, 2014).

71 Li, Z.-W. et al. Photo-induced thermo-optical refraction switching by a graphene-assisted silicon microring resonator. *J. Lightwave Technol.* **39,** 3471-3477 (2021).

72 Cheng, J. et al. Multimodal deep learning using on-chip diffractive optics with in situ training capability. *Nat. Commun.* **15,** 6189 (2024).

73 Feng, C. et al. A compact butterfly-style silicon photonic-electronic neural chip for hardware-efficient deep learning. *ACS Photonics* **9,** 3906-3916 (2022).